# Seasonal-to-Multiyear Wind Forecast Skill Across the Global Wind Fleet

Gan Zhang[1], Stephen Yeager[2] and Isla R. Simpson[2]

[1] Department of Climate, Meteorology and Atmospheric Sciences, University of Illinois Urbana–Champaign, Urbana, IL, USA

[2] Climate and Global Dynamics Laboratory, NSF National Center for Atmospheric Research, Boulder, CO, USA

Corresponding author: gzhang13@illinois.edu

# Abstract

Seasonal-to-multiyear wind forecasts could inform maintenance, reserve procurement and hedging, but their skill has been assessed in limited regions and rarely beyond twelve months. We evaluate hindcasts of seasonal-mean 10 m wind speed from the CESM2 Seasonal-to-Multiyear Large Ensemble (SMYLE) against two atmospheric reanalyses. Focusing on hindcasts initialized in 1958–2017, we compare the hindcasts with an uninitialized large ensemble to separate the contribution of initialization from that of external forcing. Initialization adds significant skill at seasonal range in seven of the ten regions. Forecasts are skillful throughout the first year in northeast Brazil and India, with correlations up to 0.77, and in winter along the coast of China. This skill comes mostly from tropical modes that SMYLE predicts well, particularly the El Niño–Southern Oscillation (ENSO). Beyond twelve months, detrended skill persists up to 13–16 months in northeast Brazil and 22 months in India’s April–June season. However, more than half of regional capacity lies where the wind is modulated by extratropical modes such as the North Atlantic Oscillation (NAO). SMYLE represents the NAO realistically but does not predict it well. In the ten analysis regions, about two thirds of capacity sit where SMYLE’s margin over persistence is too small to detect. A second system, E3SMv2.1-SMYLE, predicts the winter NAO better and is more skillful where most capacity lies. Therefore, part of CESM2-SMYLE’s skill shortfall reflects a particular prediction system rather than a limit of predictability. Our analyses also suggest that seasonal counts of wind-drought days are predicted about as well as mean wind, and that detrended skill is insensitive to the reanalysis except in India and southeastern Australia.

# 1. Introduction

Wind power is now an important component of the global electricity system. Installed capacity reached 1,299 GW at the end of 2025, after a record 165 GW was added that year (GWEC 2026). As wind’s share of generation grows, power systems become more sensitive to year-to-year climate variability (Bloomfield et al. 2016) and to prolonged low-wind events (Raynaud et al. 2018; Ohlendorf and Schill 2020). Meanwhile, long-term changes in near-surface wind speed may affect the resource itself (e.g., Zeng et al. 2019; Zhang 2025). Skillful seasonal-to-interannual wind forecasts could therefore inform maintenance scheduling, reserve procurement and hedging (Torralba et al. 2017; Lledó et al. 2019). Much of the recent growth, however, is occurring in China and other emerging economies, outside the regions where most studies of long-range wind predictability have focused.

Seasonal predictability stems largely from slowly varying boundary conditions, especially tropical sea surface temperatures (SST), and is generally higher in the tropics than over extratropical land (Doblas-Reyes et al. 2013). Studies of wind skill reflect this. Bias-adjusted global forecasts show wind skill mainly in the tropics (Torralba et al. 2017). Yang et al. (2024) found significant winter and spring skill over the US Southern Great Plains driven by ENSO teleconnections, at leads of up to seven to nine months, with correlations above 0.6 up to four months. For Texas, Zhang et al. (2024) showed that an ENSO-conditioned statistical model has potential skill for monthly wind and solar supply, and energy demand one to six months ahead. In China, winter mean wind speed is skillfully forecast along the coast of the South China Sea, related to skillful ENSO forecasts, and over northern-central China (Bett et al. 2017; Lockwood et al. 2019). In Europe, skill depends on the North Atlantic Oscillation (NAO). Some systems predict the winter NAO skillfully at seasonal range (Scaife et al. 2014), with useful skill for European wind and energy demand (Clark et al. 2017) up to about a year ahead (Dunstone et al. 2016).

Seasonal-to-multi-year skill depends on the prediction system and on how skill is attributed. Models can carry a predictable NAO signal that is too weak relative to their noise, so that perfect-model skill, with which a model predicts its own members, underestimates the predictability of the real world (Eade et al. 2014; Scaife and Smith 2018). Combining skillfuly predicted North Atlantic SST or circulation with the observed relationship can recover skill that a system’s own surface fields miss, for decadal means of late-winter precipitation (Simpson et al. 2019) and of winter offshore wind capacity factors in northern Europe (Hutchins et al. 2025). Prediction is also moving towards a seamless treatment of subseasonal to decadal timescales (Merryfield et al. 2020), with large initialized ensembles such as the CESM2 Seasonal-to-Multiyear Large Ensemble (SMYLE). SMYLE’s ENSO forecasts retain correlations above 0.5 beyond twelve months (Yeager et al. 2022; Mao et al. 2026), while its winter NAO skill is essentially zero (Yeager et al. 2022). Comparing initialized forecasts with an uninitialized large ensemble separates the skill supplied by initialization from that of externally forced trends (Smith et al. 2019).

Despite these advances, three gaps limit the utility of prediction information on these timescales for the wind sector. First, skill is reported for regions or grid cells rather than for the installed fleet, so it is unclear how much skill reaches the locations of the fleet and how aggregation choices (e.g., capacity-based weighting) change the answer. Second, wind-skill assessments rarely separate the skill supplied by initialization from that of forced trends, at seasonal range or in the second year of a forecast (Boer et al. 2016; for Europe, see Moreno-Montes et al. 2026). Third, the regional pattern of skill is not consistently traced to the climate modes that produce it in the observations, or tested in more than one prediction system. We therefore address three questions.

- How is seasonal wind forecast skill distributed across the global wind fleet, and how do aggregation choices change it?

- How much of the skill is due to initialization, and does any persist beyond twelve months?

- Which climate modes carry the skill, and does its distribution depend on the prediction system?

To answer these questions, we verify CESM2-SMYLE hindcasts against ERA5, weighted by installed capacity and sampled at the locations of the operating fleet. Comparison to an uninitialized large ensemble isolates the value of initialization. Furthermore, we assess the links between observed and modeled wind and climate modes to trace the sources of skill. A second prediction system and a second reanalysis are used to test whether the results depend on the system and the verification data.

# 2. Data and methods

## 2.1 Prediction system and verification data

SMYLE (Yeager et al. 2022) is a hindcast system based on CESM2 (Danabasoglu et al. 2020). It is initialized each February, May, August and November from 1958 to 2019, from a reanalysis-forced simulation for the ocean and sea ice, the JRA-55 reanalysis for the atmosphere and an offline simulation for the land, and integrated for 24 months. We use 20 members for every initialization and verify initialization years 1958–2017 ($n = 60$), so that all leads are scored on the same start dates within the ERA5 record used here (to December 2019). To test whether the results are specific to CESM2-SMYLE, we also score E3SMv2.1-SMYLE (Golaz et al. 2022; Yeager et al., in preparation). It applies the SMYLE design to a different model with atmospheric initial conditions from ERA5 rather than JRA-55, and its control is the E3SMv2 Large Ensemble (Fasullo et al. 2024). When comparing the two systems, we score both systems with the same code for the 1970–2017 period (section S5). The verification target is the monthly-mean 10 m wind speed of ERA5 (Hersbach et al. 2020; Bell et al. 2021) and JRA-3Q (Kosaka et al. 2024). Past research suggests ERA5’s near-surface winds agree best with tall-tower observations among the global reanalyses available at the time (Ramon et al. 2019).

## 2.2 Regions, capacity weighting and fleet scoring

Ten non-overlapping regions cover the main wind-producing areas of China, Europe, India, the United States, northeast Brazil and southeastern Australia (Figure 1). Together they hold 498.7 GW of operating capacity in the Global Wind Power Tracker (Global Energy Monitor 2026); this total is the denominator for all regional percentages below. A Texas region, which overlaps the Southern Great Plains, is shown for reference only. Region means are area-weighted over each latitude–longitude box, and cross-region aggregates weight regions either equally or by installed capacity. We call the operating wind farms in a region or a country its fleet. The capacity data and their validation are described in section S1.2.

To score the hindcasts for the fleet where it stands, as in reanalysis-based simulations of national wind output (Staffell and Pfenninger 2016), every operating wind farm in the tracker dataset (18,127 farms of 10 MW and above, 1,128 GW) is assigned to the nearest cell of each dataset’s grid of about 1°, and the 2026 fleet is applied to every hindcast year. A fleet’s wind time series is the capacity-weighted mean over its cells (section S3.1), so these scores measure grid-scale skill at the fleet’s locations. This serves as a baseline before future research applies any downscaling or calibration to the predictions. We score the fleets inside the regions and the fleets of the twelve countries with the most capacity. These national fleets hold 86 % of global capacity and are scored by averaging over all four initialization months. This is because a national fleet has no single energy-relevant initialization month (§2.3). We also score seasonal counts of wind-drought days, on which a fleet’s daily wind speed falls below its own 20th percentile for that time of year in 1981–2010 (Raynaud et al. 2018; section S3.2).

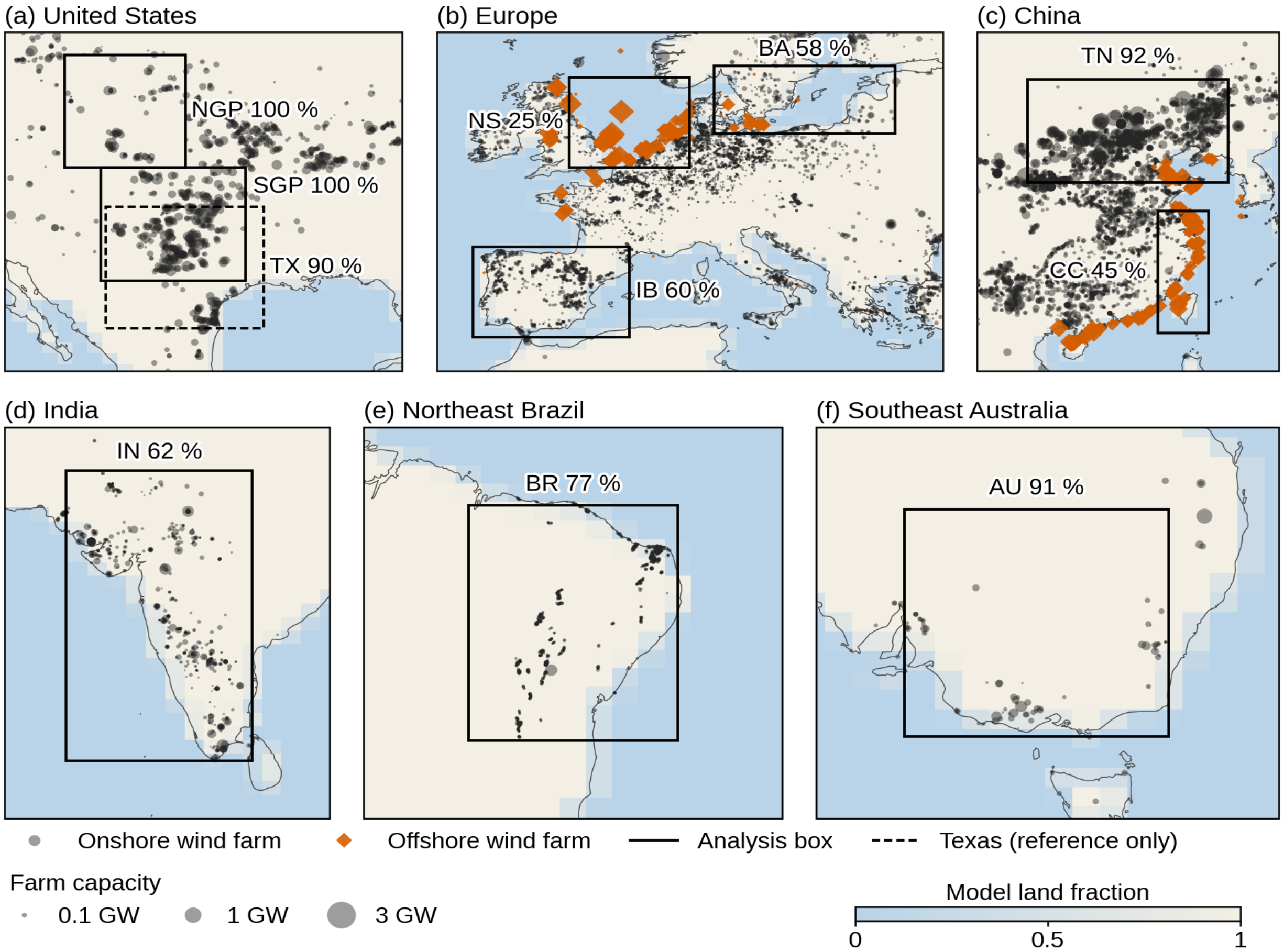

***Figure 1.*** *The ten analysis regions on the CAM model grid. Shading is CAM’s land fraction. Symbols are operating wind farms in the Global Wind Power Tracker (circles onshore,*

*diamonds offshore), with area proportional to capacity. Each box is labeled with its abbreviation and its land fraction. These regions include North Sea (NS), Baltic (BA), Iberia (IB), Northern Great Plains (NGP), Southern Great Plains (SGP), Three Norths (TN), Coastal China (CC), India (IN), northeast Brazil (BR), and southeastern Australia (AU). The dashed box is Texas, a reference region.*

## 2.3 Skill measures and reference forecasts

Anomalies are taken relative to a 1981–2010 climatology computed separately for each initialization month and lead, which removes model drift. Seasonal values are three-month means centered on each lead and computed identically for forecasts and observations. Lead n is the $n^{th}$ forecast month, counting the initialization month as Lead 1, and the lead-n window is the three-month mean centered on it. For November starts, Lead-2 window is November–January, which is the first window made up entirely of forecast months. Lead-3 window is December–February, the usual target of winter assessments (Clark et al. 2017). Short- and long-lead skill are computed in two steps: each window at leads 2–4 or 13–23 is correlated with the observations, and these correlations are then averaged across leads and all four initialization months, unless stated otherwise. We report the anomaly correlation coefficient (ACC), tested with effective degrees of freedom (von Storch and Zwiers 1999) and false-discovery-rate control (Benjamini and Hochberg 1995; Wilks 2016). We also report probabilistic metrics, including the fair continuous ranked probability skill score (CRPSS) and the tercile-based ranked probability skill score (RPSS), the spread–error ratio (Fortin et al. 2014) and the ratio of predictable components (RPC; Eade et al. 2014). Because the record contains forced trends, every correlation is also reported after linear detrending. Confidence intervals come from a joint moving-block bootstrap that resamples initialization years in blocks of three, simultaneously for all regions, leads and initialization months (Künsch 1989; Wilks 1997).

The primary reference forecast is persistence of the observed anomaly in the month before initialization, the most recent month observed at the start date, evaluated at leads 2–4 for one energy-relevant initialization month per region (Table S1). A region counts as significantly outperforming persistence if a one-sided test (Williams 1959; Siegert et al. 2017), which compares two correlations with the same observations, gives $p < 0.05$ at any of the three leads. A false-discovery-controlled rule selects the same regions (Table S2). Section S2.3 also tests persistence of the three-month mean anomaly.

### 2.4 Contribution of initialization and sources of skill

We measure the value of initialization with the residual correlation of Smith et al. (2019). This is computed against the CESM2 Large Ensemble (Rodgers et al. 2021), which shares SMYLE’s model and grid. Residual correlation is the partial correlation between the observations and the initialized ensemble mean after the uninitialized ensemble mean has been regressed out of both. A long-lead residual correlation counts as evidence only where the initialized forecast’s own correlation is also significant. Otherwise, it can arise in edge cases like the uninitialized ensemble correlating negatively with the observations. And since a finite uninitialized ensemble estimates the forced response with sampling noise, regressing it out leaves part of the forced signal in both the observations and the initialized forecast. In regions with strong forced signals, residual correlation is therefore biased upward and is treated as an upper bound.

To identify the origins of skill, we test three links for each climate mode, region and target season. To attribute skill to a mode, the observed wind must follow the mode, SMYLE must predict the mode, and SMYLE’s wind must respond to the mode as the observed wind does. The verified correlation then divides into a part mediated by the mode and a remainder (section S4). The mediated part is the product of two correlations with the observed index: that of the observed wind and that of SMYLE's wind. This part is high only if SMYLE both predicts the mode and responds to it. The remainder comes from the parts of the two winds that the index does not explain. The split is statistical, not causal. In this analysis, observed SST indices are from ERSSTv5 (Huang et al. 2017), and circulation indices are from ERA5.

## 3. Results

### 3.1 Skill by region, season and lead

Significant correlations are concentrated over the tropical Pacific, Indian and Atlantic oceans, where the ENSO-related wind response dominates (Figure 2). Most wind capacity, however, lies outside these areas and in the extratropics (Figure 1 and 2e). Correlation skill also depends strongly on forecast lead and initialization month (Figure 3). Short-lead correlation ranges from 0.58 in northeast Brazil and 0.43 in India to 0.09 or less in the Baltic, the Three Norths region of China and the North Sea. These averages conceal strong seasonality. Coastal China, for example, reaches 0.55 for its winter season forecast from November, but only 0.18–0.22 from the other initialization months. This is consistent with the ENSO-related winter skill along the South China Sea coast in GloSea5 (Bett et al. 2017). The Southern Great Plains skill (Figure 3e) is broadly consistent with Yang et al. (2024), which also reported highest skill in winter and spring and traced it to ENSO.

Across the ten regions, four initialization months, and twenty-two leads, 97 out of 880 correlations survive false-discovery control. The highest correlation value (0.77) is for northeast Brazil’s February–April season forecast from February. In this region and India, significant correlations extend across leads of the first year (Figure 3). Such regional high prediction skill has received relatively little attention in past research and is likely valuable as wind energy continues expanding in those regions.

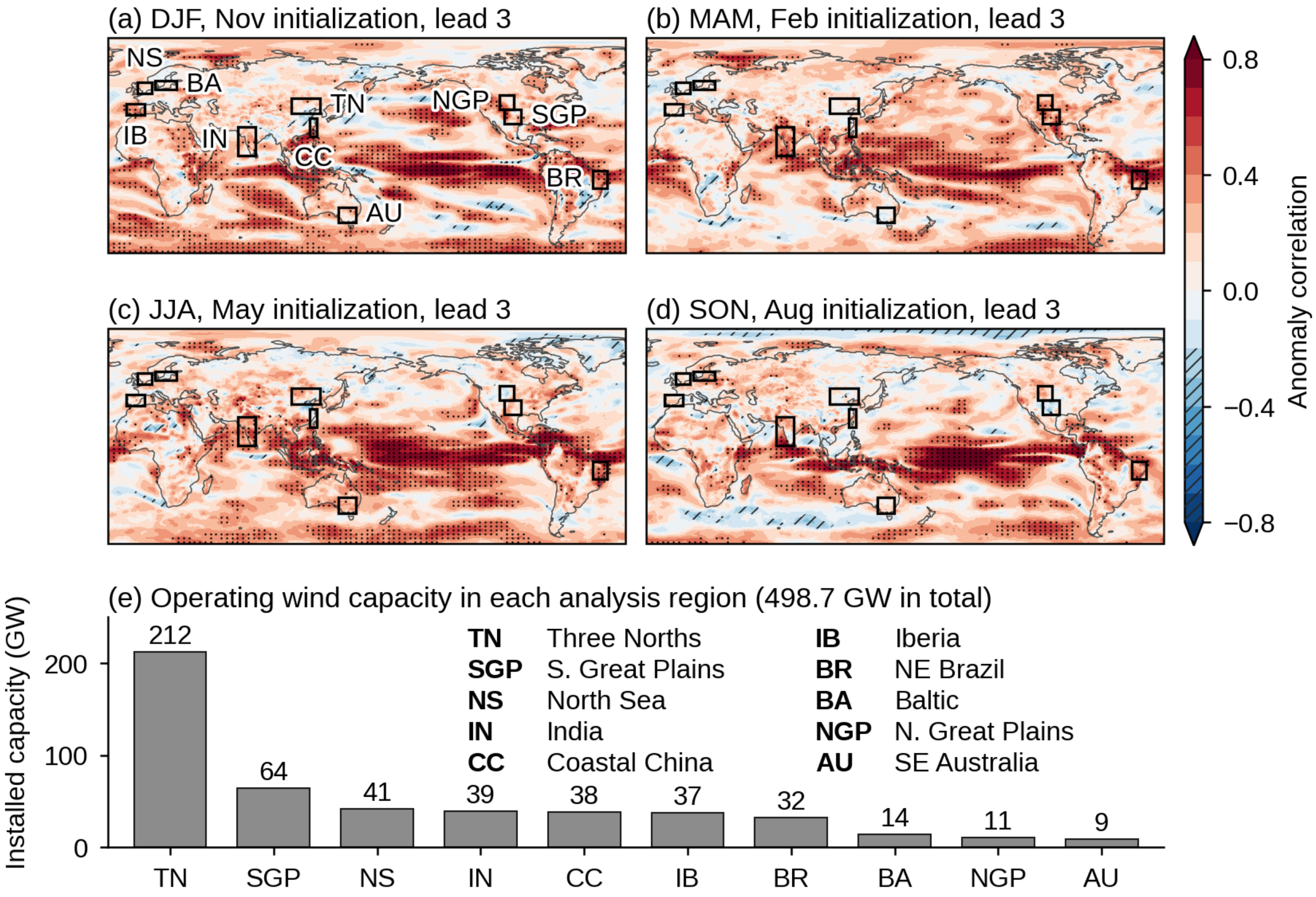

***Figure 2.*** ***(a–d)*** *Anomaly correlation of seasonal-mean 10 m wind speed between CESM2-SMYLE and ERA5 at Lead-3 window (i.e., lead months 2 to 4), for the initialization that targets each season (initializations 1958–2017). Stippling marks correlations significant at the 5 % level with effective degrees of freedom after Benjamini–Hochberg false-discovery control, shown at every third grid point. Hatching marks correlations below −0.2. Boxes mark the ten analysis regions, labelled in (a).* ***(e)*** *Operating wind capacity in each region (Global Energy Monitor 2026).*

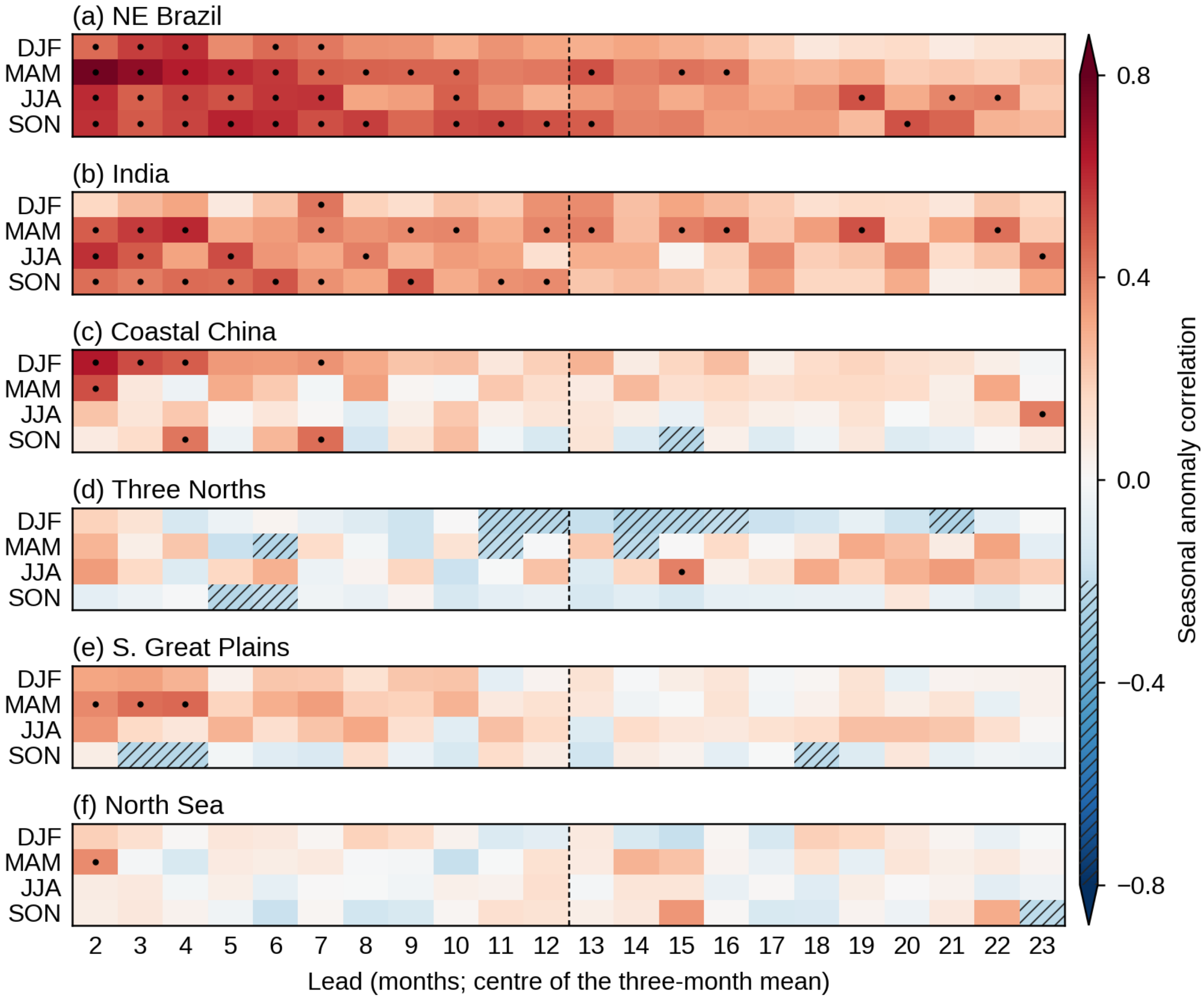

***Figure 3.*** *Seasonal anomaly correlation of CESM2-SMYLE with ERA5 by target season and lead (leads 2–23; initializations 1958–2017). The panels show the three regions with the highest short-lead correlation (a–c), as well as the three regions with the largest fleets (d–f): the Three*

*Norths (212 GW), the Southern Great Plains (64 GW) and the North Sea (41 GW). Each row groups the three-month windows whose central month falls in that season (e.g., MAM: February–April, March–May and April–June), so the target window changes along each row. Dots mark season–lead combinations surviving false-discovery-rate control on raw correlation, and hatching marks correlations below −0.2. The dashed line separates leads up to 12 months from the 12–24-month window. The full eleven-region version is Figure S1.*

## 3.2 Initialization, reference forecasts and probabilistic skill

Initialization adds value at the seasonal range in most regions (Figure 4a). At short lead, the initialized forecast has a higher correlation with ERA5 than the uninitialized ensemble in every region except the Three Norths. In this region, a forced downward trend gives the uninitialized ensemble the higher correlation (0.17 against 0.08; section S6). The residual correlation indicates the skill added beyond the uninitialized ensemble, and it is positive in all ten regions and significant in seven, all but the North Sea, the Baltic and the Three Norths. The residual correlation is largest in northeast Brazil (0.57), India (0.37), the Northern Great Plains (0.31) and coastal China (0.29). Beyond twelve months (Figure 4b), the residual correlation is significant only in northeast Brazil (0.26), India (0.11) and coastal China (0.07), and the first two are upper bounds because the uninitialized ensemble also correlates with the observations there (§2.4). Pooled over the 440 long-lead combinations of region, initialization month and lead, detrended correlation is ~0.03 (0.003 to 0.054; Table 1), so most long-lead correlation comes from trends. Northeast Brazil’s spring season and India’s April–June season stand out (Figure S4), but neither is significant against both reanalyses after accounting for selection (section S2.2).

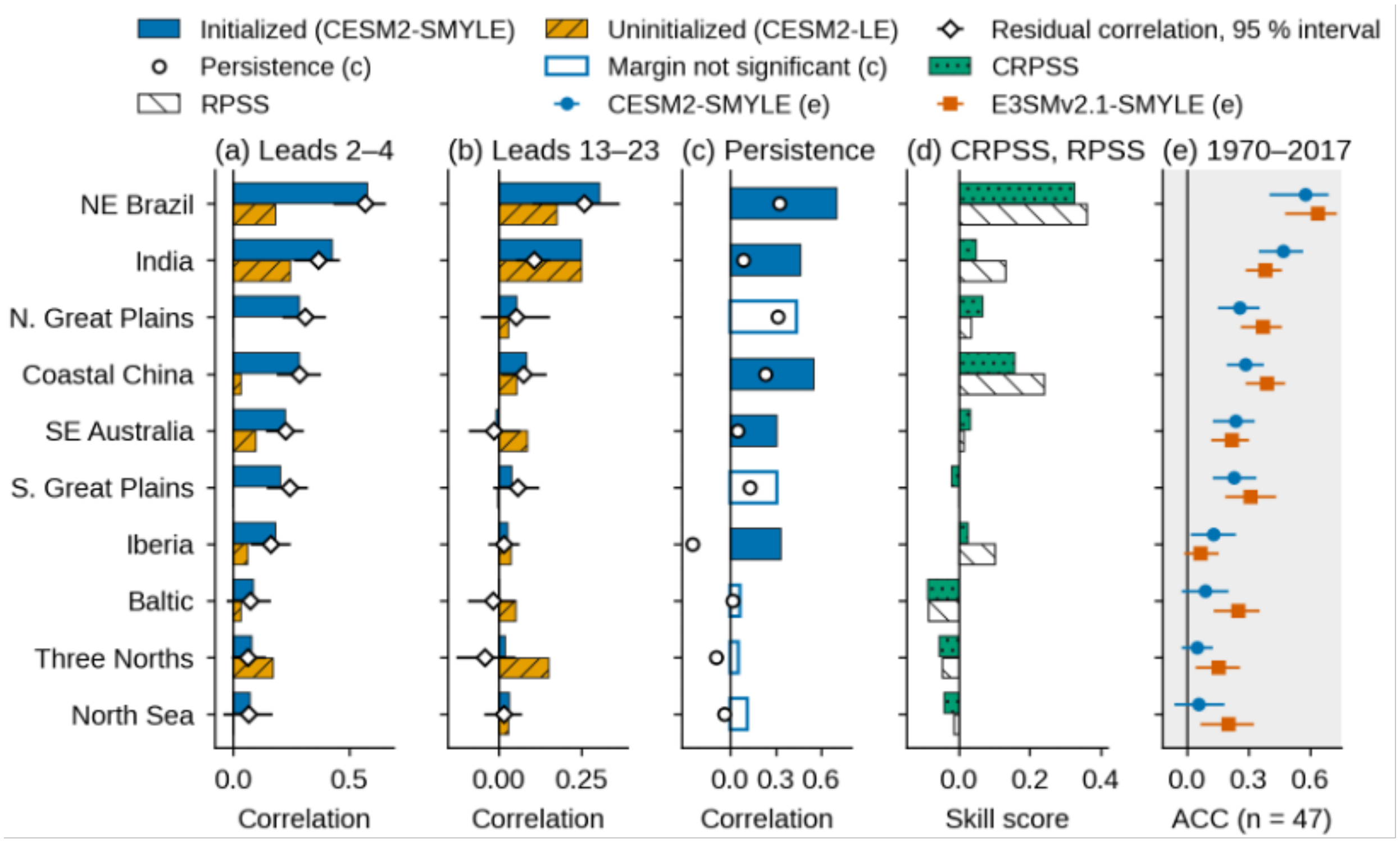

***Figure 4. (a, b)*** *Region-mean correlation of the initialized (CESM2-SMYLE) and uninitialized (CESM2 Large Ensemble, CESM2-LE) ensemble means with ERA5 at leads 2–4 (a) and 13–23 (b), for initializations from 1958 to 2017 ($n = 60$), averaged over all four initialization months, with residual correlation and its 95 % joint-block-bootstrap interval. (c) Correlation of CESM2-SMYLE (bars) and of persistence of the observed ERA5 anomaly in the month before initialization (circles) with ERA5, averaged over leads 2–4, for each region’s own energy-relevant initialization month (Table S1). Solid bars mark regions where CESM2-SMYLE’s margin over persistence is significant at any of leads 2–4 ($p < 0.05$; section S2.3), and open bars mark the rest. Against JRA-3Q, persistence is stronger and the regions that pass differ (section S6). (d) Continuous ranked probability skill score (CRPSS) and ranked probability skill score (RPSS), both relative to climatology, at leads 2–4 for the same initialization months as (c), whereas (a, b) average all four initialization months. (e) A second system: short-lead (leads 2–4) anomaly correlation (ACC) of CESM2-SMYLE (circles) and E3SMv2.1-SMYLE (squares) with ERA5 on the initialization years both systems cover, 1970–2017 without 1972 ($n = 47$; shaded), averaged over the four initialization months. CESM2-SMYLE’s values therefore differ slightly from those in (a). E3SMv2.1-SMYLE’s February ensembles have 16 members. Whiskers are each system’s own 95 % joint-block-bootstrap interval. Their overlap is not a test of the difference,*

*which is significant in aggregate but for no single combination of region, initialization month and lead. Against JRA-3Q the ten-region difference is not significant, although the capacity-weighted difference is significant against both reanalyses in the satellite era 1979–2017 (section S6).*

SMYLE also outperforms persistence (Figure 4c). Averaged over leads 2–4 of each region’s energy-relevant initialization month, its correlation is higher in all ten regions, and the margin is significant at one or more leads in five (Iberia, India, northeast Brazil, coastal China and southeastern Australia). Persistence is strongest in the Northern Great Plains (0.47 at lead 2), against 0.64 for SMYLE and 0.05 for the uninitialized ensemble (Table S2). In this case, SMYLE’s margin is not significant, and outperforming the uninitialized ensemble does not guarantee outperforming persistence.

Probabilistic skill is weaker than the correlations suggest. Across the 120 short-lead combinations of region and window, the median CRPSS is −0.015 and the median RPSS +0.013, and both are negative beyond twelve months. At each region’s energy-relevant initialization month, short-lead CRPSS is below 0.07 in eight regions and negative in four (Figure 4d). The ensemble is close to well dispersed, cross-validated recalibration lifts the median CRPSS only to +0.016 (section S2.4), and measured correlation shows no sign of understating predictability (Table S3).

## 3.3 Distribution of skill and capacity

In the ten regions, 69 % of the installed capacity lies where SMYLE does not significantly outperform persistence in the short lead (Figure 4c). These regions include the Three Norths, both Great Plains regions, the North Sea and the Baltic. While the capacity-weighted skill margin over persistence (+0.16) is significant in aggregate, the margins in these five regions (0.05–0.18) are smaller than the 0.22–0.30 that 60 years of hindcasts can detect. Verified against JRA-3Q instead of ERA5, the share is 63 % but with both Great Plains regions passing, and India and southeastern Australia failing. Across ten regions, a rank correlation between capacity and skill is not significant (Spearman $\rho = -0.41$, $p = 0.24$).

Weighting by capacity rather than by region lowers the skill of every aggregate in the same direction (Table 1). Short-lead correlation falls from 0.24 to 0.19, and short-lead residual correlation from 0.24 to 0.18. Sampling the in-region fleets at their farms’ grid cells instead of whole regions lowers capacity-weighted short-lead correlation further, from 0.19 to 0.15 (Table 1; Figure 5a). The reduction is significant for both raw and detrended data, and more than half of it comes from the Three Norths. Extending the scope to the national fleets, which adds their farms outside the regions, changes the correlation by a further −0.03, which is not significant (Figure 5a).

***Table 1.*** *Cross-region aggregates of skill, from region means to the fleet. Short lead is leads 2–4 and long lead is leads 13–23. Each value is the mean of the correlations of the individual three-month windows for each forecast lead, across all four initialization months. Columns give area-weighted region means, weighted equally or by installed capacity, the same in-region fleets sampled at the grid cells of their farms, and the national fleets (86 % of global capacity), also sampled at the grid cells of their farms. Confidence intervals are given in Table S4.*

| Aggregate | Regions, equal weight | Regions, capacity-weighted | Farm cells, capacity-weighted | National fleets, capacity-weighted |
| --- | --- | --- | --- | --- |
| Short-lead ACC | 0.24 | 0.19 | 0.15 | 0.12 |
| Short-lead ACC, detrended | 0.24 | 0.18 | 0.15 | 0.15 |
| Short-lead residual correlation | 0.24 | 0.18 | 0.14 | 0.12 |
| Long-lead ACC, detrended | 0.03 | 0.01 | −0.01 | −0.02 |
| Long-lead residual correlation | 0.05 | 0.02 | 0.00 | −0.03 |

Among the national fleets (Figure 5b), correlation ranges from 0.59 in Brazil and 0.42 in India to values indistinguishable from zero in China, Germany and the United Kingdom. Against JRA-3Q, the near-zero values holds only after detrending, because the trends of the two reanalyses differ (section S6). The five national fleets that do not significantly outperform persistence hold 68 % of national-fleet capacity. Furthermore, we found that seasonal counts of wind-drought days are predicted about as well as seasonal-mean wind (section S3.2), and that offshore capacity only marginally better than onshore capacity (section S3.3).

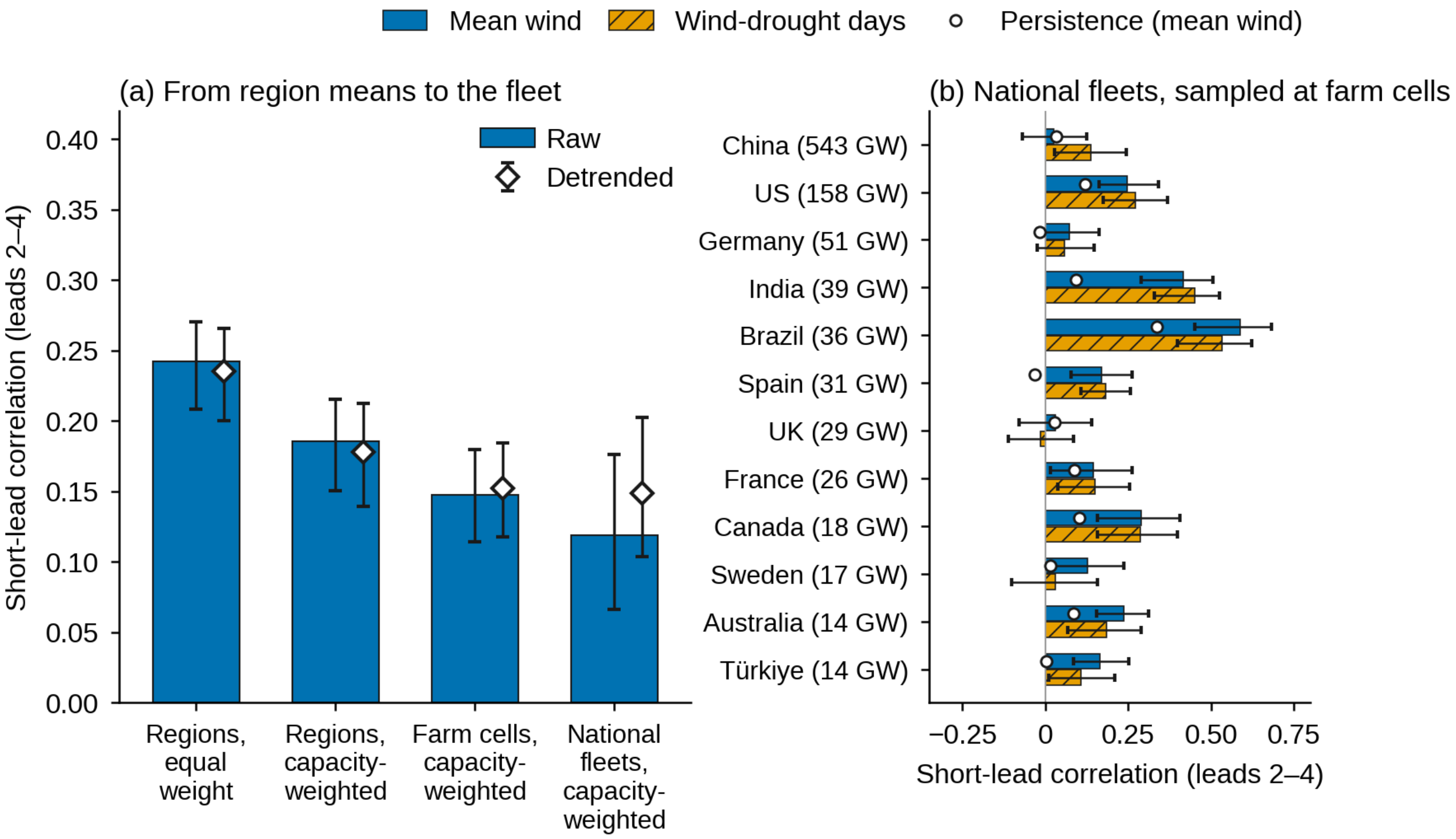

***Figure 5.*** *Seasonal skill at the location of the fleet.* ***(a)*** *Short-lead (leads 2–4) seasonal correlation, all four initialization months averaged, at each aggregation step. The panel shows region means weighted equally, region means weighted by installed capacity, the same in-region fleets sampled at the grid cells of their farms, and the national fleets (86 % of global capacity). Bars are raw correlation and diamonds detrended. Whiskers are 95 % joint-block-bootstrap intervals.* ***(b)*** *Correlation of seasonal-mean wind speed (solid) and of seasonal counts of wind-drought days. The latter is defined as the days when the fleet’s capacity-weighted daily wind speed falls below its own 20th percentile (hatched), with 95 % intervals. National fleets are ordered by capacity. Circles are persistence of the month before initialization for mean wind.*

## 3.4 Sources of skill

Prediction skill generally appears where a climate mode that SMYLE predicts controls the observed wind (Figure 6; section S4). SMYLE predicts the tropical modes well, with detrended correlations between predicted and observed indices of 0.76–0.96 for Niño-3.4 at leads 2–4, and at least 0.47 for the Indian Ocean basin and the tropical Atlantic meridional gradient. Its skill for the extratropical circulation is low, especially over the North Atlantic basin. The correlation of its predicted NAO with the observed NAO does not exceed 0.16 outside February–April and May–July. Of the 120 short-lead combinations of region and window, the 35 whose observed wind is significantly linked to a well-predicted mode. Their mean detrended correlation with ERA5 is 0.40, against 0.16–0.17 for the others.

In each region’s energy-relevant season, about 70 % of the detrended correlation in northeast Brazil, coastal China and both Great Plains regions passes through the observed tropical modes (§2.4). The proportion is 42–75 % when averaged over all initialization months (Table S5). Adding the CESM2 Large Ensemble's forced response to the indices barely changes it (Figure 6). Overall, ENSO dominates in coastal China and the Great Plains. There, a La Niña-like state strengthens the northeasterly winter monsoon along the Chinese coast (Wang et al. 2000) and the westerlies across the Plains. In northeast Brazil, El Niño and a warmer northern tropical Atlantic together displace the ITCZ northward and strengthen the southeasterly trades in the wet season (Nobre and Shukla 1996). In India, La Niña and a cool Indian Ocean strengthen the pre-monsoon and monsoon flow, accounting for the April–June and October–December skill.

The low-skill regions appear to share a common explanation. In the Three Norths, the North Sea and the Baltic, the observed wind follows the NAO. Within the ensemble, SMYLE’s wind responds to the NAO about as strongly as the observed wind does, but SMYLE does not skillfully predict the NAO itself. An exception supports this finding. In February–April, when SMYLE does predict the NAO (correlation 0.48), North Sea and Baltic skill appears (0.38 and 0.37). The uneven distribution of SMYLE’s skill across the fleet is thus consistent with how well the controlling circulation modes are predicted. A similar limit applies in coastal China. Specifically, its winter wind is driven about as strongly by the Siberian High as by ENSO, but SMYLE does not predict the Siberian High in midwinter.

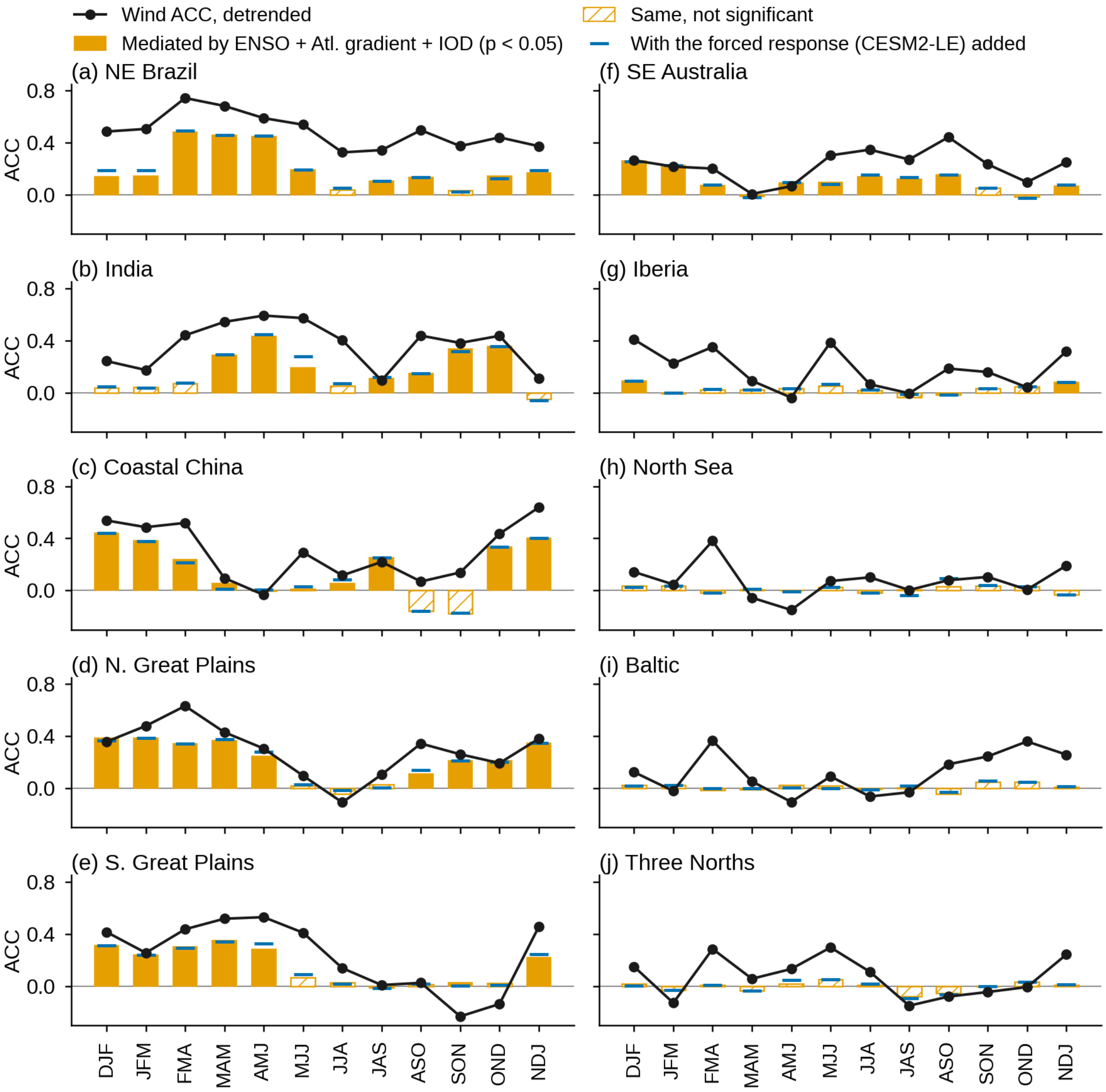

***Figure 6.** Sources of seasonal skill by region and target season. Lines show the detrended correlation of CESM2-SMYLE with ERA5 wind for each three-month target season, forecast at leads 2–4. Bars show the part mediated by the observed tropical modes, including Niño-3.4, the tropical Atlantic meridional gradient, and the Indian Ocean Dipole. The bars are solid where significant against 1,000 permutations of the index years ($p < 0.05$) and hatched otherwise. Short blue horizontal marks show the mediated part when the forced response of the CESM2 Large Ensemble is added to the set. Regions with substantial skill are on the left and regions*

*with little skill on the right. The North Sea and Baltic skill in February–April passes through the North Atlantic Oscillation, which is not in the set shown (section S4).*

How unevenly skill is distributed also depends partly on the prediction system. E3SMv2.1-SMYLE is more skillful where most capacity is installed, mainly in the North Sea, the Baltic and the Three Norths (Figure 4e). Against ERA5, its capacity-weighted advantage survives matching the two ensembles’ sizes and dropping the February starts. Against JRA-3Q, the advantage is significant only in 1979–2017 and only with the Three Norths. However, CESM2-SMYLE started from ERA5 (Simpson 2026) does not support that the differences arise from the ERA5 initial conditions. In winter forecasts from November, E3SMv2.1-SMYLE predicts the NAO relatively well with detrended correlation 0.20–0.35, against −0.10 to 0.10 for CESM2-SMYLE. Pooled over those seasons, its North Sea and Baltic skill is higher by 0.24 (95 % interval 0.06–0.41). In February–April, when both systems predict the NAO, the difference is small and not significant (Table S6). Because CESM2-SMYLE’s wind follows the NAO within its ensemble at least as strongly as E3SMv2.1-SMYLE's, its low western-Europe skill reflects its winter NAO forecast rather than its representation of the wind.

## 4. Conclusions and Discussion

Seasonal wind forecasts are skillful for part of the global wind fleet. In CESM2-SMYLE, skill follows the climate modes the system predicts well (e.g., ENSO) and extends through the first year in northeast Brazil and India, and through winter along the coast of China. More than half of the capacity in the analysis regions, however, lies where the wind is modulated by the NAO, which the system represents realistically but does not predict well (Yeager et al. 2022). Capacity-weighted skill is therefore relatively low, and about two thirds of the regional capacity lies where SMYLE’s margin over persistence is too small to detect. Because E3SMv2.1-SMYLE predicts the winter NAO better and is more skillful where most capacity lies, part of this shortfall reflects the prediction system rather than a limit of predictability.

The identified skill can be useful for energy applications. Short-lead correlations of 0.4–0.6, which come with positive probabilistic skill (section S2.4), can inform planning decisions such as maintenance scheduling and reserve procurement, notably in Brazil and India. Correlation is higher in years when SMYLE forecasts an ENSO event, but in terms of forecast error such years are better predicted only in the Northern Great Plains (section S4). Because wind in several regions depends on the same ENSO pattern, their forecasts and the implications for multi-region energy portfolios warrant further study.

Some findings depend on the verification data. Against JRA-3Q, aggregate skill is unchanged and no single combination of region, season and lead differs significantly in detrended correlation (Table S7). However, region-mean detrended skill falls in India (0.37 to 0.22) and in southeastern Australia after 1979. The reanalyses differ most in the trends and multi-year variability of near-surface wind over land (Ramon et al. 2019; Fan et al. 2021). Observed land winds weakened and then partly recovered (Vautard et al. 2010; Zeng et al. 2019), and models miss some recent winter wind trends (Chou et al. 2026). Raw correlations, national-fleet scores and persistence therefore depend on the reanalysis. We treat detrended correlation as the robust measure of the skill realized by initialization within these hindcasts. Raw correlation, which includes the trends that stakeholders also experience, is reported as well (section S6).

Several limitations remain. We evaluate 10 m wind speed rather than hub-height wind or generation. Verified against ERA5 100 m wind over 1958–2017, short-lead correlations change by at most 0.04 in any region or fleet (section S1.1), but 10-m wind can diverge from hub-height wind more substantially at finer spatiotemporal scales. Our scores are also grid-scale estimates, and downscaling or calibration to the farms, for example with machine learning, may recover some skill. Additionally, each national fleet is scored as a single capacity-weighted mean, whereas energy planning must also consider constraints within and across regional grids, such as transmission.

For most of the capacity in the analysis regions, the path to more useful seasonal forecasts runs through NAO prediction. CESM2-SMYLE’s weakness there is consistent with its documented lack of NAO skill (Yeager et al. 2022), which E3SMv2.1-SMYLE partly overcomes in winter. Testing more systems, including hybrid AI–physics models that now make useful seasonal predictions (Kent et al. 2025; Zhang et al. 2025), would show how general this dependence on the prediction system is.

# Acknowledgements

G.Z. thanks NCAR’s Computational and Information Systems Laboratory for computing resources. Capacity data are used under CC BY 4.0 from Global Energy Monitor. G.Z. is supported by the U.S. National Science Foundation Award AGS-2327959 and RISE-2530555. G.Z. acknowledges computational support from Anthropic. S.Y. and I.R.S. are supported by the NSF National Center for Atmospheric Research, which is a major facility sponsored by the NSF under Cooperative Agreement No. 1852977. Additional support was provided by the Regional and Global Model Analysis (RGMA) program of the U.S. Department of Energy, Office of Biological and Environmental Research (BER), through Lawrence Livermore National Laboratory subaward DE-AC52-07NA27344, Lawrence Berkeley National Laboratory subaward DE-AC02-05CH11231, and Pacific Northwest National Laboratory subaward DE-AC05-76RL01830.

# AI disclosure statement

During the preparation of this manuscript, the authors used Claude (Anthropic), through Claude Code, to support code development, data analysis, drafting, editing and verification. The authors reviewed, validated and critically assessed all AI-assisted outputs and take full responsibility for the content of the manuscript.

# Data availability statement

The CESM2-SMYLE hindcast archive, ERA5, JRA-3Q, ERSSTv5, and the CESM2 Large Ensemble are publicly available via the NSF Geoscience Data Exchange (https://gdex.ucar.edu/datasets/). The E3SMv2.1-SMYLE hindcasts and the E3SMv2 Large Ensemble were obtained from NCAR’s Climate and Global Dynamics Laboratory. Derived skill tables and analysis code will be deposited in a public repository. The intermediate fields from which all results are computed are archived on NCAR GLADE campaign storage and are available from the corresponding author on request.